\documentclass[11pt,letterpaper]{article}
\usepackage[hmargin=0.96in,vmargin=0.9in,footskip=28pt]{geometry}
\usepackage{lmodern}
\usepackage{amsmath,amssymb,amsthm,booktabs}
\usepackage{xcolor}
\definecolor{link}{RGB}{14,75,96}
\usepackage[colorlinks,allcolors=link,bookmarksnumbered=true]{hyperref}
\hypersetup{
  pdfauthor={Chenglin Fan and Mingyu Kang},
  pdftitle={Counting Hamiltonian Cycles and Perfect Matchings in 2\string^(n-\unichar{937}(n)) Time}}
\newtheorem{theorem}{Theorem}
\newtheorem{lemma}[theorem]{Lemma}
\newtheorem{corollary}[theorem]{Corollary}

\newcommand{\haf}{\operatorname{haf}}
\newcommand{\trace}{\operatorname{tr}}
\newcommand{\diag}{\operatorname{diag}}
\newcommand{\Fp}{\mathbb F_p}
\newcommand{\HC}{\operatorname{hc}}
\newcommand{\per}{\operatorname{per}}
\newcommand{\rank}{\operatorname{rank}}
\newcommand{\poly}{\operatorname{poly}}
\newcommand{\tr}{\top}
\newcommand{\Id}{\mathrm{Id}}
\newcommand{\dif}{\mathbin{\triangle}}
\newcommand{\doi}[1]{\href{https://doi.org/#1}{\nolinkurl{doi:#1}}}
\newcommand{\arx}[1]{\href{https://arxiv.org/abs/#1}{\nolinkurl{arXiv:#1}}}

\title{Counting Hamiltonian Cycles and\\
       Perfect Matchings in $2^{n-\Omega(n)}$ Time}
\author{Chenglin Fan\thanks{Seoul National University.} \and Mingyu Kang\footnotemark[1]}
\date{}

\begin{document}
\maketitle

\begin{abstract}
We give deterministic algorithms that count Hamiltonian cycles in
$n$-vertex directed graphs and perfect matchings in $2n$-vertex
undirected graphs in $2^{n-\Omega(n)}$ time. For both problems, this
improves the $\Omega(\sqrt n)$ saving in the exponent obtained by
Li (ICALP 2026) to a linear saving.
\end{abstract}

\section{Introduction}
Throughout, $n$ denotes the number of edges in a Hamiltonian cycle
or a perfect matching. We count the former in directed graphs on
$n$ vertices and the latter in undirected graphs on $2n$ vertices.

For a matrix $A$ of order $n$ with $n\ge2$ in the first case and a
symmetric matrix $A$ of order $2n$ with $n\ge1$ in the second, define
\[
 \HC(A)=\sum_{\substack{\pi\in S_n\\\pi\text{ consists of one cycle}}}
                  \prod_{i=1}^n A_{i,\pi(i)},\qquad
 \haf(A)=\sum_{\mathcal M}\prod_{\{i,j\}\in\mathcal M} A_{ij}.
\]
When $A_{ij}$ counts arcs from $i$ to $j$, the first sum counts tours
up to cyclic rotation. Reversal generally gives a different tour.
In the second sum $\mathcal M$ ranges over partitions of the $2n$
vertices into pairs. The empty hafnian is one. Graphs of odd order
have no perfect matching. Neither count uses diagonal entries.
Logarithms are binary unless written $\ln$.

\subsection{Previous Work}
Up to polynomial factors, the subset recurrences of Bellman~\cite{bellman}
and Held and Karp~\cite{hk} give a $2^n$-time algorithm for counting
directed Hamiltonian cycles. Bj\"orklund~\cite{bjpm} computed the hafnian
in $2^n\poly(n)$ ring operations. Cygan and Pilipczuk~\cite[Theorem~5.1]{cp}
gave an inclusion--exclusion proof of this bound. For graphs of bounded
average degree, linear savings are known for cycles~\cite[Theorem~3]{bw}
and matchings~\cite[Theorem~1.2]{cp}.

For unrestricted digraphs, Bj\"orklund~\cite{bj} reduced the problem
to smaller matrices indexed by subsets and tabulated their answers.
Bj\"orklund, Kaski, and Williams~\cite{bkw} reduced the table size
using generalized Kakeya sets. Li~\cite[Theorem~1 and Corollary~2]{li}
combined such sets with higher-order interpolation to obtain
$2^{n-\Omega(\sqrt n)}$ time for both counting problems (Table~\ref{tab:history}).

\begin{table}[t]
\centering
\small
\renewcommand{\arraystretch}{1.2}
\begin{tabular*}{\linewidth}{@{\extracolsep{\fill}}lcc@{}}
\toprule
Algorithm & Hamiltonian cycles ($n$ vertices) & Perfect matchings ($2n$ vertices)\\
\midrule
Classical bounds & $2^n$~\cite{bellman,hk} & $2^n$~\cite{bjpm,cp}\\
Bj\"orklund~\cite{bj}
  & $2^{n-\Omega(\sqrt{n/\log n})}$ & ---\\
Bj\"orklund, Kaski, and Williams~\cite{bkw}
  & $2^{n-\Omega(\sqrt{n/\log\log n})}$ & ---\\
Li~\cite{li}
  & $2^{n-\Omega(\sqrt n)}$ & $2^{n-\Omega(\sqrt n)}$\\
\textbf{This paper}
  & $\boldsymbol{2^{n-\Omega(n)}}$ & $\boldsymbol{2^{n-\Omega(n)}}$\\
\bottomrule
\end{tabular*}
\caption{Deterministic exact counting on unrestricted graphs, up to polynomial factors.
A dash indicates that the cited result does not cover the problem.}
\label{tab:history}
\end{table}

For bipartite graphs with $n$ vertices on each side, the perfect
matching count is the permanent of a matrix of order $n$.
Curticapean~\cite[Theorem~1.1]{curt}
obtained a linear saving over commutative rings with identity.
Yao, Wang, and Liu~\cite[Theorem~1 and Corollary~2]{yao} improved the bound to
$1.9845^n$ up to polynomial factors. General graphs lack the
division into rows and columns used by both algorithms.

For the hafnian, Bj\"orklund, Kaski, Koana, and Nederlof~\cite[Theorem~1.4]{bkkn}
obtained a conditional linear saving under a tensor rank hypothesis.
Koana and Kumabe~\cite[p.~3]{kk} observed that Strassen's asymptotic
rank conjecture would imply a linear saving for counting directed
Hamiltonian cycles via~\cite[Theorem~5.2]{bkkn}. The lower
bound $\omega_{\mathbb C}\ge 9/4$ reported by
OpenAI~\cite[Theorem~1.1 and Section~2.4]{openai} would contradict this
conjecture. For a fixed prime,
counting directed Hamiltonian cycles modulo certain powers of that
prime admits a linear saving in expected time~\cite[Theorem~3]{bkk}.

\paragraph{Decision versus counting.}
For directed Hamiltonicity, Koana and Kumabe~\cite[Theorem~1]{kk}
gave a randomized $O(1.9133^n)$-time decision algorithm. Subexponential
decision algorithms followed, deterministic via Boolean CSP~\cite[Theorems~1.2 and~2.2]{knn}
and randomized with one-sided error via fixed-width \#SAT~\cite[Theorem~1.1]{after}.
With the parameters used for decision, both sparsifications produce
$2^{o(n)}$ spanning subgraphs of average outdegree $O(\log^4 n)$
(see~\cite[Lemma~5.1]{knn} and~\cite[Theorem~1.2 and proof of Theorem~1.4]{after}).
A tour chooses one outgoing arc per vertex. By the arithmetic--geometric
mean inequality, the sum of the unweighted tour counts is at most
$2^{O(n\log\log n)}$. For the complete loopless digraph this sum is
less than $(n-1)!$ for sufficiently large $n$, so some tours occur
in none of the listed subgraphs.

\subsection{Our Results}
\begin{theorem}\label{thm:main}
There are deterministic algorithms that count Hamiltonian cycles in
$n$-vertex directed graphs and perfect matchings in $2n$-vertex
undirected graphs in $2^{n-\Omega(n)}$ time. More generally, for an
explicit integer matrix $A$ of binary input length $N$, the following
bit bounds hold on a multitape Turing machine.
\[
\begin{array}{lll}
 \HC(A)\text{ for } A\in\mathbb Z^{n\times n}
   & 2^{(1-\varepsilon_{\mathrm H})n}\poly(N),
   & \displaystyle\varepsilon_{\mathrm H}=\frac{1}{10(2^{337}+37)},\\[6pt]
 \haf(A)\text{ for symmetric } A\in\mathbb Z^{2n\times 2n}
   & 2^{(1-\varepsilon_{\mathrm M})n}\poly(N),
   & \displaystyle\varepsilon_{\mathrm M}=\frac{1}{10(2^{94}+10)}.
\end{array}
\]
\end{theorem}
Both algorithms use exponential space, and the savings are asymptotic.
The bounds allow negative weights. Section~\ref{sec:sizes} extends the
matching bound to all cardinalities simultaneously. For simple undirected
graphs on $n\ge3$ vertices, replace each edge by two opposite arcs and
divide the directed cycle count by two.

\subsection{Technical Overview}
\paragraph{Sharing a table among subsets.}
Retain $k$ vertices for cycles or $2k$ for matchings. Each outside
vertex or auxiliary pair contributes one inclusion--exclusion bit.
In either case the $2^{n-k}$ subsets give matrices of walks between
retained vertices.
Flipping a bit may change every entry, but at a common regular point
the change has rank at most one for cycles and two for matchings.
We group subsets by Hamming distance and process their matrices as
low-rank updates to the matrix of a common center.

\paragraph{One variable per endpoint.}
Indexing the entries of a reduced matrix independently over a fixed
alphabet of size at least two costs $2^{\Theta(k^2)}$, limiting $k$ to
order $\sqrt n$ in earlier work~\cite[Section~1.4]{li}. For matchings
we mark the endpoints of edges taken from the update. For cycles the
Goulden--Jackson formula separates a determinant and a permanent.
Low rank restricts the determinant to small update minors. The permanent
can still use all rows, but its rows and columns form the two sides of
a bipartite matching problem. In both cases the base matrix determines
polynomials in $2k$ variables, one per retained vertex for matchings
and one per row or column for cycles. Each low-rank update specifies
where to evaluate these polynomials and how to combine the values.

\paragraph{Balancing the costs.}
When the pairing uses $h$ update edges, centered finite differences
express its contribution through point evaluations. Larger $h$ means
more points. Marking the complementary set gives degree $2(k-h)$,
so fewer nearby grid values suffice for each evaluation. Bounding the
product for each $h$ keeps the work per update below $2^k$ by an
exponential factor. Hamming codes give groups large enough to
amortize table construction at the same cost per member, even for
$k$ a small positive fraction of $n$.

\section{Reduction to Batched Low-Rank Queries}\label{sec:group}
Let $[j]=\{1,\ldots,j\}$, let $\Fp$ be the field of prime order $p$,
and write $A[I,J]$ for the submatrix on rows $I$ and columns $J$ in
increasing order. For each counting polynomial $\mathcal P$ the input
matrix has order $\ell n$, where $\ell$ is the number of vertices
per outside bit. We use the following two choices of parameters.
\[
 (\mathcal P,\ell,\kappa,L)=(\HC,1,38,337)\quad\text{or}\quad
                            (\haf,2,11,94).
\]
The following offline bound is proved in Sections~\ref{sec:expand}
and~\ref{sec:table}. All updates are supplied together.

\begin{lemma}[Low-rank queries]\label{lem:batch}
Let $k=\kappa r$ for an integer $r\ge 1$, and let $p>4k+1$ be prime
with $p\equiv1\pmod{26}$. Given $B,D_1,\ldots,D_q\in\Fp^{\ell k\times\ell k}$
with $\rank D_i\le\ell r$ and all matrices symmetric when $\ell=2$, one can
compute all $\mathcal P(B+D_i)$ deterministically in
\[
 \bigl(2^{Lr+k-r/10}+q\,2^{k-r/10}\bigr)\poly(k,p,\log(q+1))
 \quad\text{bit operations.}
\]
\end{lemma}

\subsection{Walk Generating Functions and Inclusion--Exclusion}\label{sec:walk}
Write $n=k+m$ with $m\ge1$. Take $k\ge2$ for cycles and $k\ge0$ for
matchings. Retain $K=[\ell k]$ and put $R=[\ell n]\setminus K$.
Partition $R$ in order into $m$ blocks of size $\ell$, indexed by $[m]$.
For matchings the blocks are auxiliary pairs and need not be graph edges.
Work modulo a prime $p>\ell n$.

For $S\subseteq[m]$, let $\Pi_S$ be block diagonal on $R$ with zero
blocks outside $S$. On each selected block put the $1\times1$ identity matrix for cycles and
$\bigl(\begin{smallmatrix}0&1\\1&0\end{smallmatrix}\bigr)$ for matchings.
With $\Id_{\ell m}$ the identity matrix and $z$ an indeterminate, set
\begin{align*}
 M_S &= \Id_{\ell m}-z\Pi_S A[R,R], & G_S &= M_S^{-1}\Pi_S A[R,K],\\
 \delta_S &= \det M_S, & B_S &= A[K,K]+zA[K,R]G_S.
\end{align*}
Since $\delta_S(0)=1$, the entries of these rational matrices have
formal power series expansions at zero. The constant term of $B_S$
counts direct edges, and for $j\ge1$,
\[
 [z^j]B_S=A[K,R](\Pi_S A[R,R])^{j-1}\Pi_S A[R,K].
\]
Each factor $\Pi_S$ visits one allowed vertex or traverses one allowed
pair. Thus an entry counts weighted walks between retained vertices
with $j$ such steps, allowing repetitions. In the matching case
reversing an alternating walk preserves its weight, so $B_S$ is symmetric.

Superimposing the auxiliary pairs on a perfect matching gives alternating
paths with endpoints in $K$ and alternating cycles contained in $R$.
A matching edge coinciding with an auxiliary pair forms a cycle of
length two. To account for the cycles, use the positive-degree terms
of the trace formula of Bj\"orklund, Gupt, and Quesada~\cite[Eq.~(3.21)]{bgq}.
Set $Z_S=1$ for Hamiltonian cycles and, for matchings, set
\[
 Z_S=\exp\left(\sum_{j=1}^m\frac{z^j}{2j}
        \trace\bigl((\Pi_S A[R,R])^j\bigr)\right)\bmod z^{m+1}.
\]
In the matching case $2m\le 2n<p$, so the denominators $2j$ and
the factorials in the truncated exponential are invertible.

The walk reduction of Bj\"orklund~\cite[Lemmas~4 and~5]{bj} and the
paired reduction of Li~\cite[Corollary~16 and Theorem~17]{li} take
the common form
\begin{equation}\label{eq:walk}
 \mathcal P(A)=[z^m]\sum_{S\subseteq[m]}(-1)^{m-|S|} Z_S\,\mathcal P(B_S).
\end{equation}
Indeed, expand a cycle on $K$ or a pairing of $K$ by replacing each
edge by a walk. Read each undirected path from its smaller endpoint.
Include the closed walks from the traces, with an auxiliary step first.
A term using exactly the blocks in $S_*\subseteq[m]$ has the same
weight for all $S\supseteq S_*$. Its signs sum to $(1-1)^{m-|S_*|}$.
At degree $m$ every surviving term therefore uses each block once.
This excludes loops in $R$, since a loop would require a second visit
to its block. Although $\mathcal P(B_S)$ ignores the diagonal of $B_S$,
we retain it for the rank bound in Lemma~\ref{lem:near}.

For directed cycles, cutting at the visits to $K$ recovers the unique
expansion of each tour. For matchings, the walks now form disjoint
paths and cycles. A cycle on $j$ pairs has $2j$ readings, one per
starting vertex, including when $j=1$. The factor $1/(2j)$ cancels
these choices. For $i$ cycles the $i!$ orders cancel $1/i!$ in the
exponential. Deleting the auxiliary edges leaves a perfect matching,
and superimposing them recovers the components uniquely. This also
proves~\eqref{eq:walk} for $k=0$ in the matching case.

For example, with $K=\{1,2\}$, one pair $\{3,4\}$ and $S=\{1\}$,
the coefficient of $z$ in $(B_S)_{12}$ is $A_{13}A_{24}+A_{14}A_{23}$.
The coefficient of $z$ in $Z_S$ is $A_{34}$, supplying the remaining
term $A_{12}A_{34}$.

\subsection{Rank Bounds and Coefficient Recovery}\label{sec:rank}
Call $\lambda\in\Fp$ \emph{regular for $S$} if $\delta_S(\lambda)\ne0$.

\begin{lemma}\label{lem:near}
For $S,C\subseteq[m]$ and $\lambda$ regular for both,
\[
 \rank\bigl(B_S(\lambda)-B_C(\lambda)\bigr)\le\ell|S\dif C|.
\]
\end{lemma}
\begin{proof}
Evaluate at $\lambda$. Subtracting the two systems for $G_S,G_C$ gives
\[
 M_C(G_S-G_C)=(\Pi_S-\Pi_C)(A[R,K]+\lambda A[R,R]G_S).
\]
Left multiplication by $\lambda A[K,R]M_C^{-1}$ gives $B_S-B_C$.
The factor $\Pi_S-\Pi_C$ has one invertible block of order $\ell$
for each index in $S\dif C$ and zero blocks elsewhere.
\end{proof}

\paragraph{Why keep the full rational functions?}
Truncation preserves~\eqref{eq:walk} but can destroy the rank bound
after evaluation. Take $\ell=1$, $k=m=2$, $A[K,K]=0$,
$A[K,R]=A[R,K]=\Id_2$ and
$A[R,R]=\bigl(\begin{smallmatrix}0&1\\1&0\end{smallmatrix}\bigr)$.
For $S=\{1,2\}$ and $C=\{2\}$,
\[
 B_S-B_C=\frac{z}{1-z^2}\begin{pmatrix}1&z\\z&z^2\end{pmatrix},
 \qquad
 (B_S-B_C)\bmod z^3=\begin{pmatrix}z&z^2\\z^2&0\end{pmatrix}.
\]
The first matrix has rank at most one at common regular points. The
second has determinant $-z^4$ and also equals $\delta_S B_S-\delta_C B_C$.
Thus clearing denominators separately can have the same effect.
We also retain diagonal entries. For matchings, adding one auxiliary
pair with no internal edge and unit edges to all retained vertices
changes $B_S$ by $2z$ times the all-ones matrix when no other pair is
allowed. Erasing the diagonal gives full rank at nonzero points since
$2k-1$ and $-1$ are nonzero modulo $p$ for $k\ge1$.

\paragraph{Coefficient recovery.}
Suppose $k\ge1$. By the adjugate formula, $\delta_S$ and each entry
of $\delta_S B_S$ have degree at most $\ell m$. Since $\mathcal P$ on $\ell k$ vertices is homogeneous of degree $k$,
$f_S(z)=\mathcal P(\delta_S B_S)=\delta_S^k\mathcal P(B_S)$
has degree at most $\ell mk$. Fix a pool of $\ell m(k+2)+1$ distinct
field elements, taking $p$ larger than this number. For a subset $S$
with center $C$ as in Section~\ref{sec:partition}, at most $2\ell m$
points are roots of $\delta_S\delta_C$. Take the first $\ell mk+1$
common regular points in residue order. At each, query with $B=B_C(\lambda)$ and
$D=B_S(\lambda)-B_C(\lambda)$. Only after the query do we multiply
the answer by $\delta_S(\lambda)^k$.
Interpolate $f_S$ from the products and $\delta_S$ from the determinants.
Since $\delta_S(0)=1$, series division gives $[z^m](Z_S f_S/\delta_S^k)$.
The factor $Z_S$ is needed only at zero through degree $m$.
All remaining work per subset is polynomial in $n,p$.

\subsection{Grouping by Hamming Distance}\label{sec:partition}
To balance the costs in Lemma~\ref{lem:batch}, we use groups of
size $2^{Lr}$. Put
\[
 b_{\mathrm H}=2^L-1,\qquad
 r=\left\lfloor\frac{n}{b_{\mathrm H}+\kappa}\right\rfloor,\qquad
 k=\kappa r,\qquad m=n-k.
\]
Suppose $r\ge1$. Since $m\ge b_{\mathrm H}r$, split the first
$b_{\mathrm H}r$ bits into $r$ code blocks of length $b_{\mathrm H}$.
Copy the remaining bits unchanged. On each code block use the binary
Hamming code~\cite{hamming}. Label its positions by the nonzero vectors
of $\mathbb F_2^L$. Add the labels at the ones and, if the sum is
nonzero, flip the bit with that label. The corrected word has sum zero.
Its preimages are exactly itself and its $b_{\mathrm H}$ neighbors at
distance one, since flipping one bit adds its label to the sum.
For example, two-bit labels give centers $000$ and $111$ with
four words each.
Thus the resulting center $C$ satisfies $|S\dif C|\le r$. Each center
has $(b_{\mathrm H}+1)^r=2^{Lr}$ preimages and there are $2^{m-Lr}$
centers. Lemma~\ref{lem:near} gives $\rank D\le\ell r$.

Enumerate all $S$ and sort their queries by $(C,\lambda)$. Members of
a group may use different sets of regular points. Each $(C,\lambda)$
batch has $q\le 2^{Lr}$ queries, so $\log(q+1)\le Lr+1$ in
Lemma~\ref{lem:batch}. Each center gives at most
$\ell m(k+2)+1$ nonempty batches, and each member contributes exactly
$\ell mk+1$ queries across batches. Sort the answers back by $S$ for
interpolation. By Lemma~\ref{lem:batch}, the cost per prime up to
polynomial factors in $n,p$ is bounded by
\begin{equation}\label{eq:cost}
\begin{aligned}
 &\underbrace{(\ell m(k+2)+1)2^{m-Lr}2^{Lr+k-r/10}}_{\text{preparation}}
   +\underbrace{(\ell mk+1)2^m2^{k-r/10}}_{\text{queries}}\\
 &\qquad=(2\ell m(k+1)+2)\,2^{m+k-r/10}=(2\ell m(k+1)+2)\,2^{n-r/10}.
\end{aligned}
\end{equation}
This covers listing the $2^m$ subsets and sorting polynomial-length
records by the tape procedure in Section~\ref{sec:joint}.

\subsection{Integer Reconstruction and Bit Complexity}\label{sec:integer}
\begin{proof}[Proof of Theorem~\ref{thm:main} assuming Lemma~\ref{lem:batch}]
Put $A_{\max}=\max(1,\max_{ij}|A_{ij}|)$. Each count sums at most
$(\ell n)!$ terms of degree $n$, so its absolute value is at most
$H_0=(\ell n)!\,A_{\max}^n$. Scan primes $p\equiv1\pmod{26}$
above $\max\{\ell n,4k+1,\ell m(k+2)+1\}$ until their product
exceeds $2H_0$. This makes the signed answer unique
by the Chinese remainder theorem. At most $1+\lfloor\log(2H_0)\rfloor
=O(N^2)$ primes suffice. By the prime number theorem for arithmetic
progressions~\cite[Section~27.11]{dlmf}, the number of primes up to
$N^5$ in this class is asymptotic to $N^5/(12\ln(N^5))$. The cutoff
excludes at most $O(N^2)$ primes. Hence the scan ends by $N^5$ for
sufficiently large $N$. Trial division, reduction of the input and
Chinese remaindering all take polynomial time in $N$.

If $r=0$, use~\eqref{eq:walk} with $k=0$ for matchings. For cycles use
\[
 \HC(A)=\sum_{\substack{S_0\subseteq[n]\\1\in S_0}}(-1)^{n-|S_0|}
                       (A[S_0,S_0]^n)_{1,1}.
\]
Only length-$n$ closed walks from vertex 1 visiting every vertex
survive. Both cases take $2^n\poly(N)$ time.

Thus~\eqref{eq:cost} and the case $r=0$ give $2^{n-r/10}\poly(N)$
bit operations. Since $r/10>n/(10(b_{\mathrm H}+\kappa))-1/10$,
the two choices of $(\kappa,L)$ give the stated constants. For zero-one
inputs $N=O(n^2)$, so half the linear saving absorbs the polynomial
factor for sufficiently large $n$.
\end{proof}

\section{Reducing Low-Rank Queries to Point Evaluations}\label{sec:expand}
Fix an update $D$ in Lemma~\ref{lem:batch}. In both cases we pair
subsets of $2k$ coordinates using the symmetric matrix
\[
 \widehat D=
 \begin{cases}
  \begin{pmatrix}0&D\\ D^\tr&0\end{pmatrix} & \text{for directed cycles},\\[3pt]
  D & \text{for matchings}.
 \end{cases}
\]
The two off-diagonal blocks act between disjoint coordinate spaces,
so the first matrix has rank $2\rank D$. Thus $\rank\widehat D\le2r$
in both cases. For a $2k$-tuple $x$ and $Q\subseteq[2k]$, write
$x_Q=\prod_{i\in Q}x_i$. When the $x_i$ are indeterminates, define
$\Phi_{\widehat D}$ on squarefree monomials of even degree by
$\Phi_{\widehat D}(x_Q)=\haf(\widehat D[Q,Q])$ and extend linearly.

\subsection{Polynomials for the Base Matrix}
\paragraph{Perfect matchings.}
For $0\le h\le k$, let $Q$ mark the endpoints of the $h$ edges taken
from $D$. The remaining vertices are paired using $B$. Writing
$\bar Q=[2k]\setminus Q$, the hafnian expansion~\cite[Lemma~18]{li}
therefore gives
\begin{equation}\label{eq:base}
 F_h(x)=\sum_{\substack{Q\subseteq[2k]\\|Q|=2h}}
               \haf(B[\bar Q,\bar Q])\,x_Q,\qquad
 \haf(B+D)=\sum_{h=0}^k\Phi_{\widehat D}(F_h).
\end{equation}

\paragraph{Directed Hamiltonian cycles.}
For $|I|=|J|$, the permanent $\per B[I,J]$ sums the weights of all
bijections from $I$ to $J$. The determinant includes their signs.
Both take value one on the empty matrix.

Fix $v\in[k]$ and write $\bar T=[k]\setminus T$. For any $k\times k$ matrix $H$,
the Goulden--Jackson formula~\cite[Theorem~4.1]{gj} is
\begin{equation}\label{eq:filter}
 \HC(H)=\sum_{T\subseteq[k]\setminus\{v\}}(-1)^{|T|}
                  \det H[T,T]\,\per H[\bar T,\bar T].
\end{equation}
Indeed, for a fixed permutation, $T$ can be any union of its cycles
avoiding $v$. Including a cycle of length $j$ contributes the sign
$(-1)^j(-1)^{j-1}=-1$. Thus the choices cancel unless the permutation
is a single cycle, in which case only $T=\varnothing$ contributes.

Apply~\eqref{eq:filter} to $H=B+D$. Suppose the determinant uses
entries of $D$ on rows $I$ and columns $J$. Its contribution is
\[
 (-1)^{s_T(I)+s_T(J)}
 \det D[I,J]\det B[T\setminus I,T\setminus J],
\]
where $s_T(I)$ sums the positions of $I$ in the increasing list of $T$, starting at one.
Moving the selected rows to the front takes $s_T(I)-\binom{|I|+1}{2}$
swaps, and likewise for columns. The two binomial terms cancel in
the parity. Since $\rank D\le r$, only $|I|=|J|\le r$ matter.

For the permanent the analogous expansion has no signs and no rank
cutoff. Even the all-ones matrix has rank one and permanent $k!\ne0$.
In fact, with $H=B+D$,
\[
 \per H[\bar T,\bar T]=
 \sum_{\substack{X,Y\subseteq\bar T\\|X|=|Y|}}
 \per D[X,Y]\,\per B[\bar T\setminus X,\bar T\setminus Y].
\]
For $X,Y\subseteq[k]$ of equal size let $Q(X,Y)=X\cup\{k+j:j\in Y\}$.
Every nonzero pairing on $Q(X,Y)$ joins a row to a column, so
$\Phi_{\widehat D}(x_{Q(X,Y)})=\per D[X,Y]$.
For $I,J\subseteq[k]\setminus\{v\}$ with $|I|=|J|\le r$ and $0\le h\le k$,
collect the base terms in
\begin{align}
 F_{I,J,h}(x)
  &=\sum_{\substack{T\subseteq[k]\setminus\{v\}\\ I\cup J\subseteq T}}
    (-1)^{|T|+s_T(I)+s_T(J)}\det B[T\setminus I,T\setminus J]\notag\\
  &\hspace{12mm}\cdot
    \sum_{\substack{X,Y\subseteq\bar T\\|X|=|Y|=h}}
    \per B[\bar T\setminus X,\bar T\setminus Y]\,x_{Q(X,Y)}.
    \label{eq:f}
\end{align}
Of the $h+|I|$ entries from $D$, $h$ occur in the permanent and $|I|$
in the determinant. Applying the functional gives
\begin{equation}\label{eq:separate}
 \HC(B+D)=\sum_{\substack{I,J\subseteq[k]\setminus\{v\}\\|I|=|J|\le r}}
          \det D[I,J]\sum_{h=0}^k\Phi_{\widehat D}(F_{I,J,h}).
\end{equation}
The sum over $T$ is confined to preprocessing. For fixed $h$, there
are at most $\Gamma^r$ base polynomials, where $\Gamma=(38^{38}/37^{37})^2$
for cycles and $\Gamma=1$ for matchings.
Indeed, for cycles each of $I,J$ has at most
$\sum_{j=0}^r\binom{38r}{j}\le 37^r(1+1/37)^{38r}$ choices by the
binomial theorem.

\subsection{A Low-Rank Hafnian Expansion}\label{sec:labels}
Let $F$ be a base polynomial in~\eqref{eq:base} or~\eqref{eq:f} for a
fixed $h$. It is homogeneous of degree $2h$ and multiaffine, meaning
that every variable has degree at most one. We use the low-rank
hafnian expansion of~\cite[Appendix~C]{bgq} over $\Fp$. For the related
pairing of linear forms in the permanent, see~\cite[Lemma~2.3]{bar}.

Put $s=\rank\widehat D$. In odd characteristic we can compute
\[
 \widehat D=U\diag(c_1,\ldots,c_s)U^\tr,\qquad U\in\Fp^{2k\times s},
\]
without extracting square roots. For a nonzero symmetric remainder $H$ choose $\nu$ with
$\nu^\tr H\nu\ne0$. Use a coordinate vector at a nonzero diagonal
entry or, if the diagonal vanishes, the sum of two coordinate vectors
at a nonzero off-diagonal entry. Subtract $(H\nu)(H\nu)^\tr/(\nu^\tr H\nu)$.
The new kernel contains the old kernel and also $\nu$. A rank-one
change lowers rank by at most one, hence by exactly one here.
Iterating from $\widehat D$ gives the factorization in polynomial time.

Introduce variables $a=(a_1,\ldots,a_s)$, one per label. For
$\alpha\in\mathbb Z_{\ge0}^s$, write $|\alpha|=\sum_\sigma\alpha_\sigma$
and $a^\alpha=\prod_\sigma a_\sigma^{\alpha_\sigma}$, and likewise
for $c^\alpha$. Then
\begin{equation}\label{eq:pair}
 \Phi_{\widehat D}(F)=\sum_{|\alpha|=h}
   c^\alpha\left(\prod_{\sigma=1}^s(2\alpha_\sigma-1)!!\right)
   [a^{2\alpha}]F(Ua).
\end{equation}
Consider one monomial $x_Q$. Expanding
$\widehat D_{ij}=\sum_\sigma c_\sigma U_{i\sigma}U_{j\sigma}$
on each edge assigns its endpoints the same label. Conversely,
expanding $(Ua)_Q$ assigns each vertex a label and supplies the factors
$U_{i\sigma}$. A pairing respecting these labels exists precisely when
all counts are even. For $2\alpha_\sigma$ vertices of label $\sigma$
there are $(2\alpha_\sigma-1)!!$ pairings, each contributing the same
additional factor $c_\sigma^{\alpha_\sigma}$. We take $(-1)!!=1$.
For example, four vertices of one label admit three pairings, whereas
two vertices of each of two labels admit only one.

\subsection{Centered Finite Differences}\label{sec:diff}
The target exponents in~\eqref{eq:pair} are even. Centering each
difference at zero lets us collect contributions to the same point
across all $\alpha$. Bulmer et al.~\cite[Eqs.~(B10)--(B11)]{bulmer}
apply finite differences to auxiliary pairs in a loop hafnian sieve.
Here the coordinates are the labels of $\widehat D$.

For a univariate polynomial $\psi$ and $0\le j\le k$, taking $2j$
forward differences starting at $-j$ gives the centered difference
\[
 \sum_{i=-j}^j(-1)^{j-i}\binom{2j}{j+i}\psi(i).
\]
On a polynomial of positive degree at most $2k<p$, one difference
lowers the degree by one and multiplies the leading coefficient by
the old degree. The sum therefore
annihilates powers below $2j$ and sends the $2j$th power to $(2j)!$.

Apply this operation in each coordinate of $F(Ua)$ with
$j=\alpha_\sigma$. A monomial can survive only if its exponents are at least
$2\alpha$ coordinatewise. Since $Ua$ is linear in $a$, the exponents
sum to $2h=2|\alpha|$. Hence they equal $2\alpha$, and the multiplier
is $\prod_\sigma(2\alpha_\sigma)!$. In~\eqref{eq:pair} the resulting factorials
simplify by $(2j-1)!!/(2j)!=1/(2^j j!)$. Thus an offset
$\beta_\sigma$ with $|\beta_\sigma|\le j=\alpha_\sigma$ contributes
the factor
$(-1)^{j-\beta_\sigma}\binom{2j}{j+\beta_\sigma}c_\sigma^j/(2^j j!)$
in that coordinate.
For fixed $\beta$ the only constraint linking the coordinates of
$\alpha$ is their sum. Recording it with $\zeta$ and writing
$\|\beta\|_1=\sum_\sigma|\beta_\sigma|$ gives
\begin{align}
 \Phi_{\widehat D}(F)
 &=\sum_{\substack{\beta\in\mathbb Z^s\\\|\beta\|_1\le h}}
       \omega_{h,\beta} F(U\beta),\label{eq:collect}\\
 \omega_{h,\beta}
 &=[\zeta^h]\prod_{\sigma=1}^s\left(
      \sum_{j=|\beta_\sigma|}^h(-1)^{j-\beta_\sigma}
       \binom{2j}{j+\beta_\sigma}\frac{c_\sigma^j \zeta^j}{2^j j!}
       \right).\label{eq:weight}
\end{align}
Reduce $\beta$ modulo $p$ when forming $U\beta$. Multiplication
modulo $\zeta^{h+1}$ computes each weight in polynomial time without
listing the contributing vectors $\alpha$. When $s=0$ the empty
product in~\eqref{eq:weight} is one and only $h=0$ contributes.

\subsection{Evaluation by Complementation}\label{sec:dual}
As $h$ grows, more vectors $\beta$ are allowed in~\eqref{eq:collect}.
We reduce the cost per point by switching to the complementary
polynomial of degree $2(k-h)$. For
$F(x)=\sum_{|Q|=2h}\varphi_Q x_Q$ put
$F^\vee(x)=\sum_{|Q|=2h}\varphi_Q x_{\bar Q}$.
The complement is in all of $[2k]$. In~\eqref{eq:f} it includes both
copies of every index of $T$. If $x$ has no zero coordinate, then
$F(x)=x_{[2k]}F^\vee(x^{-1})$, with inversion taken coordinatewise.

For $x=U\beta$ with zero coordinates, interpolate
$F(x+\gamma\mathbf 1_{2k})$ in $\gamma$, where $\mathbf 1_j$ denotes
the all-ones column of length $j$. At most $2k$ shifts give a zero
coordinate. Since $p>4k+1$, we can choose $2h+1$ admissible shifts
and recover the value at zero by the degree bound $2h$.
Thus each term of~\eqref{eq:collect} uses only polynomially many
evaluations of $F^\vee$.

\section{Tabulation and Multipoint Evaluation}\label{sec:table}
For each admissible shift $\gamma$ in Section~\ref{sec:dual}, we need
$F^\vee$ at $\xi=(U\beta+\gamma\mathbf 1_{2k})^{-1}$. We use the
curves of Bj\"orklund, Kaski, and Williams~\cite[Lemma~1]{bkw} and
interpolation with multiplicities~\cite{bggku,li}. We store only
values and recover local expansions from neighboring grid points.

\subsection{Tabulation on Translated Grids}\label{sec:build}
Put $d=(p-1)/26$ and
\[
 W=\{\rho^d:\rho\in\Fp\},\qquad
 \Lambda=\{(u_1-u_0,\ldots,u_{2k}-u_0):u_0,\ldots,u_{2k}\in W\}.
\]
The nonzero elements of $\Fp$ form a cyclic group of order $26d$,
so $W$ has $26$ nonzero elements and zero. For each base polynomial $F$ and
$u_0\in W$, tabulate $F^\vee$ on $(W-u_0)^{2k}$. Retaining
separate copies where the grids overlap costs at most a factor of $27$.

For matchings, compute the coefficients of~\eqref{eq:base} by
tabulating the hafnians of all even principal submatrices of $B$ in
order of size, starting with the empty hafnian. For nonempty even
$I\subseteq[2k]$, pair $i=\min I$ with each possible partner to get
\[
 \haf(B[I,I])=\sum_{j\in I\setminus\{i\}}B_{ij}\,
      \haf(B[I\setminus\{i,j\},I\setminus\{i,j\}]).
\]
This takes $2^{2k}\poly(k,p)$ time.

For cycles, fix $I,J,h$ in~\eqref{eq:f}. There are at most $5^k$
triples $(T,X,Y)$, since each index belongs to $T$ or has one of
four membership patterns in $X,Y$. Compute each determinant by
elimination and each permanent by Ryser's formula~\cite{ryser}.
For a matrix $H$ of order $j$,
\[
 \per H=\sum_{S_{\mathrm{col}}\subseteq[j]}(-1)^{j-|S_{\mathrm{col}}|}
          \prod_{i=1}^j\sum_{j'\in S_{\mathrm{col}}} H_{ij'}.
\]
Inclusion--exclusion forces every column to be chosen. Sorting by
monomial and adding coefficients gives all coefficients for this
$I,J,h$ in $10^k\poly(k,p)$ time.

For fixed $F,u_0$, index the coefficients of $F^\vee$ by binary exponent vectors
of length $2k$, filling missing entries with zeros. Evaluate one
coordinate at a time. For coordinate $i$, fix the other indices and replace the
two entries $\iota_0,\iota_1$ for exponents zero and one by the $27$ entries
$\iota_0+(u_i-u_0)\iota_1$ for $u_i\in W$. After $j$ coordinates the array
has $27^j2^{2k-j}$ entries and gives the coefficients in the remaining
variables at every choice of the first $j$ coordinates. At $j=2k$
we have the desired values. Including all $u_0$, the cost per polynomial is
$27^{2k}\poly(k,p)$.

\subsection{Interpolation from Neighboring Grid Points}\label{sec:read}
For any $\xi\in\Fp^{2k}$ define
\[
 g_i(t)=(t+\xi_i/d)^d-t^d,\qquad g=(g_1,\ldots,g_{2k}).
\]
Since $1\le d<p$, each $g_i$ has degree at most $d-1$ and
coefficient $\xi_i$ at $t^{d-1}$. Homogeneity gives
\begin{equation}\label{eq:leading}
 F^\vee(\xi)=[t^{2(k-h)(d-1)}]F^\vee(g(t)).
\end{equation}
For $\tau\in\Fp$, the point $\eta=g(\tau)$ lies in $\Lambda$ on the
grid with $u_0=\tau^d$. We need the expansion at $\tau$ through order
$e_h=\lfloor (k-h)/13\rfloor$.
For each coordinate choose $\eta'_i\in W-u_0$ different from $\eta_i$.
Break ties by residue order.
With $w=t-\tau$, put
\[
 \Delta_i(w)=g_i(\tau+w)-\eta_i,\qquad
 \chi_i(w)=\frac{\Delta_i(w)}{\eta'_i-\eta_i}.
\]
For $E\subseteq[2k]$, let $\eta^{(E)}$ have coordinate $\eta'_i$
on $E$ and $\eta_i$ elsewhere. Interpolating at the two values
of each coordinate gives
\begin{equation}\label{eq:nearby}
 F^\vee(g(\tau+w))\equiv
 \sum_{\substack{E\subseteq[2k]\\|E|\le e_h}} F^\vee(\eta^{(E)})
       \prod_{i\in E}\chi_i(w)\prod_{i\notin E}(1-\chi_i(w))
       \pmod{w^{e_h+1}} .
\end{equation}
Indeed, for a polynomial affine in coordinate $i$ the two interpolation
weights are $1-\chi_i(w)$ and $\chi_i(w)$. Applying this identity
successively gives equality with a sum over all $E$. Each $\chi_i(0)$
vanishes, so every term with $|E|>e_h$ is divisible by $w^{e_h+1}$.

The moduli $(t-\tau)^{e_h+1}$ for $\tau\in\Fp$ are pairwise coprime.
Their product has degree $p(e_h+1)$, and
\[
 \deg F^\vee(g(t))\le 2(k-h)(d-1)<p(e_h+1)
\]
because $2(k-h)<26(e_h+1)$ and $d-1<p/26$.
Univariate Chinese remaindering recovers the polynomial, hence
\eqref{eq:leading}. The number of table reads for one point is
$p\sum_{j=0}^{e_h}\binom{2k}{j}$. Computing the weights, summing
the residues and interpolating cost polynomial time in $k,p$ per read.

\subsection{Preprocessing and Query Complexity}\label{sec:joint}
\begin{proof}[Proof of Lemma~\ref{lem:batch}]
There are at most $(k+1)\Gamma^r$ base polynomials. Since
$10<27^2$, preprocessing costs at most $\Gamma^r 27^{2k}$ up to
polynomial factors. For a query, fix $h$ and let $0<y<1$. Every
vector in~\eqref{eq:collect} satisfies $y^{\|\beta\|_1}\ge y^h$.
Summing over all integer vectors gives
\[
 \#\{\beta\in\mathbb Z^s:\|\beta\|_1\le h\}
 \le y^{-h}\left(1+2\sum_{j\ge1}y^j\right)^s
 \le y^{-h}\left(\frac{1+y}{1-y}\right)^{2r}.
\]
For the reads at a single $\tau$, use $13e_h\le k-h$ to obtain
\[
 \sum_{j=0}^{e_h}\binom{2k}{j}
 \le y^{-13e_h}\sum_{j=0}^{2k}\binom{2k}{j}y^{13j}
 \le y^{-(k-h)}(1+y^{13})^{2k}.
\]
The factors $y^{-h}$ and $y^{-(k-h)}$ multiply to $y^{-k}$ for
every $h$. The degrees, shifts and nodes contribute only polynomial
factors. Including the choice of $I,J$ for cycles, the work per query
up to these factors is bounded by
\[
 \left[\Gamma\left(\frac{1+y}{1-y}\right)^2
            \left(\frac{(1+y^{13})^2}{y}\right)^\kappa\right]^r .
\]
Take $y=73/100$. For each of the two triples $(\kappa,L,\Gamma)$, clearing denominators
verifies the two rational inequalities
\[
 (\Gamma\,27^{2\kappa})^{10}<2^{10(L+\kappa)-1},\qquad
 \left[\Gamma\left(\frac{173}{27}\right)^2
  \left(\frac{(100^{13}+73^{13})^2}{73\cdot100^{25}}\right)^\kappa
 \right]^{10}<2^{10\kappa-1}.
\]

\paragraph{Sequential implementation.}
With polynomial delay, enumerate the admissible pairs $(I,J)$ for
cycles and the vectors $\beta$ and sets $E$ for both problems.
For $\beta$ and $E$, every prefix
respecting the size bound extends by zeros. Before reading any table,
generate the requests in~\eqref{eq:nearby} in order of update, base
polynomial, $\beta$, shift, node and subset $E$. Attach a sequence
number, the indices, $\xi$, the factor $(U\beta+\gamma\mathbf 1_{2k})_{[2k]}$,
the weight $\omega_{h,\beta}$ and, for cycles, $\det D[I,J]$.
Use $\gamma=0$ when no shift is needed. Sort the requests and the
completed table once each by polynomial identifier, $u_0$ and $\eta^{(E)}$.
A single merge scan serves the entire batch, reusing each value for
all requests with the same key. Sort the responses
by sequence number. Accumulate one residue at a time, recover
$F^\vee(\xi)$, multiply by the shift factor, interpolate in $\gamma$
and sum~\eqref{eq:collect} and then~\eqref{eq:base} or~\eqref{eq:separate}.

For the principal submatrix recurrence, sort requests at each size by
the smaller subset and answers by the larger one. At each grid
coordinate sort by polynomial identifier, translation and all other
indices, processing all tables in one scan per coordinate. The stage count,
record lengths and key lengths are polynomial in $k,p,\log(q+1)$.
Stable binary radix sort on padded keys uses a constant number of tape
scans per bit, including rewinds. Starting at the least significant bit,
distribute records onto two tapes and concatenate them in bit order.
This proves the bit bound.
\end{proof}

\section{Counting Matchings by Cardinality}\label{sec:sizes}
Write $\mu_j(A)$ for the sum of the weights of the $j$-edge matchings,
with $\mu_0(A)=1$.

\begin{corollary}\label{cor:sizes}
For a symmetric integer matrix $A$ of order $2n$ or $2n-1$ and binary
input length $N$, all $\mu_j(A)$ for $0\le j\le n$ can be computed
deterministically in $2^{(1-\varepsilon_{\mathrm M})n}\poly(N)$ bit
operations, with $\varepsilon_{\mathrm M}$ as in Theorem~\ref{thm:main}.
\end{corollary}
\begin{proof}
For order $2n-1$, first append a zero row and column. This preserves
all counts, including $\mu_n(A)=0$. Now $A$ has order $2n$. For an
indeterminate $\theta$ we have
\begin{equation}\label{eq:all}
 [\theta^j]\haf(\mathbf 1_{2n}\mathbf 1_{2n}^\tr+\theta A)
       =(2n-2j-1)!!\,\mu_j(A).
\end{equation}
The $j$ factors from $\theta A$ specify a matching. Its $2n-2j$
uncovered vertices admit $(2n-2j-1)!!$ completions of unit weight,
with $(-1)!!=1$. See also~\cite[Eq.~(5)]{efimov} for two weights.

Use Theorem~\ref{thm:main} at $\theta=0,\ldots,n$ to interpolate the
hafnian of degree at most $n$. With $A_{\max}$ as in Section~\ref{sec:integer},
each value has magnitude at most $(2n-1)!!(1+nA_{\max})^n$.
The Lagrange basis polynomials
have coefficients of polynomial bit length since their nodes are
the integers from $0$ to $n$. Thus interpolation and the exact
divisions in~\eqref{eq:all} take polynomial time in $N$.
\end{proof}

\section{Open Problems}
\paragraph{Beyond graph counting.}
Can the low-rank method give a linear saving for every
$\#\mathrm{P}$-complete problem? For a fixed polynomial-time verifier
with $b$ witness bits on inputs of length $N$, the target is
$2^{b-\Omega(b)}\poly(N)$ time. It suffices to attain this bound for
\#CircuitSAT since hardwiring the instance into the verifier circuit
leaves exactly $b$ input bits. By a result of Williams~\cite{williams},
a deterministic algorithm for \#CircuitSAT with this running time would
imply $\mathrm{NEXP}\nsubseteq\mathrm{P/poly}$.

\paragraph{Subexponential time.}
Can we count directed Hamiltonian cycles on $n$ vertices or perfect
matchings on $2n$ vertices in $2^{o(n)}$ time? Even listing the
$2^{n-k}$ subsets in~\eqref{eq:walk} would require $n-k=o(n)$
to meet this bound.

\paragraph{Polynomial space.}
Can either time bound in Theorem~\ref{thm:main} be achieved in
polynomial space? Rebuilding the tables for smaller groups can
exhaust the saving in~\eqref{eq:cost}.

\section*{AI Disclosure}
ChatGPT assisted in developing, checking, and refining some of the
algorithmic ideas and mathematical arguments in this paper. It also
helped refine the exposition and prepare verification code.
Claude Opus and Gemini Carbon were used to assist with proof
checking and numerical verification.

\pdfbookmark[1]{References}{bibliography}

\end{document}